\documentclass[cameraready]{Interspeech27}
\setlist{nosep}
\title{Leveraging Anonymized Domain Specific Data To Improve Denoising in Spontaneous Speech}

\author[affiliation={1}]{Pritish}{Chandna}
\author[affiliation={1}]{Jordi}{Janer}
\address{$^1$Voicemod Inc., Spain}
\email{pritish.chandna@voicemod.net, jordi.janer@voicemod.net}


\newcommand{\sub}[1]{udc\_subset\_#1}

\begin{document}
\maketitle

\begin{abstract}
Speech denoising is an active field of research, with several data-driven models published in recent years. The field also has high commercial relevance, given the increase in online communication in both professional and personal domains. Depending on the domain, the communication can be more emotive, with spontaneous shouts or laughter, or more narrative, as in a business meeting. While the state of the art in speech denoising has seen remarkable leaps in the last few years, the data used to train the models is usually narrative in nature, and spontaneous speech is therefore one of the most common failure points of denoising systems. In particular, denoisers generally remove long bursts of shouting, laughter, singing and other non-speech vocal sounds. To alleviate this problem, we propose to leverage an anonymous opt-in user data collection to fine-tune and train some of the state-of-the-art denoising models, and we demonstrate that domain-specific anonymized data can be used to improve the performance of generalized data-driven models.
\end{abstract}

%==========================
\section{Introduction}
\label{sec:intro}

Spoken communication increasingly happens online. Video calls, voice messages, live streams and voice chat are now everyday ways of talking, at work and in private life. Online gaming is one of the largest of these settings. Newzoo estimated 3.58 billion players worldwide in 2025, about 61\% of the world's population~\cite{newzoo2025market}. Many of them talk while they play. In a 2021 survey of US multiplayer gamers, 78\% communicated with other players during play, and two-thirds of those used voice~\cite{unity2021toxicity}. Discord, a voice and text platform that grew out of gaming, reports more than 200 million monthly active users~\cite{discord2025users}.

Players use voice chat to coordinate, and just as much to share the experience. The speech that results is spontaneous. Players react to the game as it happens, so their speech is mixed with laughter, shouts and screams, cheering, singing along and other non-verbal sounds. These are often loud and close to the microphone. The speech is recorded on consumer microphones in ordinary rooms, over keyboard and mouse clicks, desk impacts and game audio. A speech enhancer in this setting has to remove that noise without removing the player's own expressive voice.

Single-channel speech enhancement has a long history. Classical methods estimate the noise spectrum during speech pauses and remove it from the noisy short-time spectrum. Examples are spectral subtraction~\cite{boll1979suppression}, Wiener filtering and the statistical MMSE short-time spectral amplitude estimator~\cite{ephraim1984speech}, combined with noise trackers such as minimum statistics~\cite{martin2001noise}. These methods are cheap and causal, but they assume the noise is roughly stationary, so they cannot follow the clicks, impacts and game audio common in gaming.

Deep learning replaced the hand-made statistical model with one learned from data. A network is trained on clean speech artificially mixed with noise. It predicts a time-frequency mask or the clean spectrum~\cite{xu2015regression,wang2018supervised}, or works directly on the waveform (SEGAN~\cite{pascual2017segan}, Conv-TasNet~\cite{luo2019convtasnet}, Demucs~\cite{defossez2020demucs}). Later systems also model the phase, using complex spectral masks (DCCRN~\cite{hu2020dccrn}) or multi-frame complex filters (DeepFilterNet~1--3~\cite{schroeter2022deepfilternet,schroeter2022deepfilternet2,schroeter2023deepfilternet3}). Hybrid DSP/DL designs such as RNNoise~\cite{valin2018rnnoise} keep a conventional signal-processing pipeline and learn only per-band gains, which makes them small enough for any CPU. The most recent line of work is generative. Score-based diffusion models (SGMSE / SGMSE+~\cite{welker2022sgmse,richter2023sgmseplus}), stochastic regeneration (StoRM~\cite{lemercier2023storm}), Schr\"odinger bridges and flow matching generate clean speech conditioned on the noisy input instead of filtering it. They give the best perceptual quality, especially at low SNR, but need several network evaluations per utterance and usually look at the whole utterance.

In a voice chat or voice-changer application the denoiser runs live, in front of every other processing stage. Two constraints follow. First, \textbf{latency}: the model must be causal, or use only a few milliseconds of look-ahead, because algorithmic latency (window length plus look-ahead) adds directly to the conversation delay. The DNS Challenge real-time track, for example, limited it to 40\,ms~\cite{reddy2020dns}. Second, \textbf{computational load}: each frame must be processed in less than the hop time on a consumer CPU, alongside the game and the voice effects. These constraints favour small causal models such as RNNoise, DeepFilterNet3 and FastEnhancer. They rule out the generative models for live use.

Denoisers have improved greatly over the last decade, through better architectures and larger, more varied training mixtures. The clean speech they learn from has changed much less. The standard training corpora are read speech: VCTK and the VoiceBank-DEMAND benchmark, audiobook readings (LibriSpeech, LibriTTS), and the LibriVox speech of the DNS Challenge. A denoiser learns to keep what its training speech contains and to remove everything else. Laughter, shouts, screams, crying and singing are rare in these corpora. In our analysis of nine open corpora, 0.8--7.5\% of clips contain a non-speech vocal event, against 29.5\% of gaming voice-chat clips (Section~\ref{sec:analysis}). The models therefore tend to treat these sounds as noise. All four pretrained models we evaluate remove most shouting from real user recordings (Figure~\ref{fig:real_udc}), and a recent model trained explicitly on expressive speech~\cite{inworld2026isolator} still removes it. Small real-time models are the most exposed. They have little capacity to spare, and they cannot recover vocal content they have learned to suppress.

This work is framed in the context of a real-time voice enhancer used during gaming and online voice-chat communication. Voicemod\footnote{\url{https://www.voicemod.net}} is one of the leading online voice processing systems used in online gaming, with over 5 million monthly active users (MAUs). A prototypical use case is a group of online players sharing a voice-chat channel while using these voice algorithms to enhance or modify their voice during gameplay. This research aims to enhance the input signal processing pipeline within the Voicemod real-time application.

Demographics in our use case are directly correlated with gaming audiences, consisting of mostly young subjects, distributed globally and speaking different languages. While most of these users employ desktop or laptop equipment, there is a large variety of audio input devices (integrated microphones, external audio interfaces, etc.) and acoustic environments (distance to the microphone, room properties and background noises). Spontaneous speech in our use cases of interest presents challenges that are not well addressed by state-of-the-art denoisers. In particular, the user input signal has acoustic characteristics not seen during the training of these general-purpose denoising models. Non-speech vocal sounds like shouting, singing, laughter and other non-verbal expressions are commonly filtered out by the off-the-shelf denoising models evaluated in this paper. The motivation of this paper is to incorporate spontaneous speech data in the model training process, to ensure that the full expressive content is kept by the real-time voice enhancer or voice changer application.

In an internal experiment called User Data Collection (UDC), we gathered voice recordings from users of the Voicemod desktop application who explicitly opt in through an in-app data-collection consent. Recordings are stored for research-only use under an anonymized account identifier. They consist of separate speech and noise fragments between 5 and 15 seconds long, triggered by voice activity detection. The contributor base is international: the United States accounts for 37\% of recordings, followed by France (5.9\%), Germany (4.9\%), the United Kingdom (4.8\%) and Brazil (4.2\%). English is the most common application language (72\%), with French, Russian, German, Spanish and Portuguese each between 4\% and 7\%. A single 30-day window of this traffic, used for the analysis in Section~\ref{sec:analysis}, already contains 4.8 million clips (17,559 hours) from 173,000 speakers, with an average clip length of about 13\,s. We analyze this dataset in comparison to other public datasets used for training denoisers, and use it to improve the performance of several open-source state-of-the-art denoising systems.

The rest of the paper is organized as follows. Section~\ref{sec:related} presents some of the state-of-the-art denoisers and datasets. We analyze these datasets and our UDC collection in Section~\ref{sec:analysis}. The creation of subsets of the UDC collection and their use in training the denoising models are described in Section~\ref{sec:training}. We then describe the evaluation methodology (Section~\ref{sec:evaluation}) and the results of our experiments (Section~\ref{sec:results}), followed by conclusions and future work (Section~\ref{sec:conclusion}).

%==========================
\section{Related work}
\label{sec:related}

\subsection{Speech denoisers}

We study four data-driven speech denoising systems. They span the range from a tiny hybrid DSP model to an offline generative enhancer, and all four release both training code and pretrained weights, which fine-tuning requires.

\textbf{RNNoise}~\cite{valin2018rnnoise} is a hybrid DSP / deep-learning noise suppressor for 48\,kHz full-band audio. A conventional pipeline does the signal processing: 20\,ms windows with a 10\,ms hop, a spectrum grouped into 22 Bark-like bands, and a pitch-based comb filter that cleans up the noise between voice harmonics. A small recurrent (GRU) network only predicts one gain per band and a voice-activity probability from 42 hand-designed features. Learning a few band gains instead of a full spectrum keeps the model at tens of thousands of weights, so it runs on a single CPU core at a small fraction of real time. This is why RNNoise is widely embedded in communication software. Its coarse band resolution also limits how finely it can separate a voice from noise.

\textbf{DeepFilterNet}~\cite{schroeter2022deepfilternet,schroeter2022deepfilternet2,schroeter2023deepfilternet3} is a two-stage, real-time framework for 48\,kHz speech. The first stage predicts gains on an ERB-scaled envelope of the spectrum, removing most of the noise cheaply. The second stage applies deep filtering to the lower frequencies, up to about 5\,kHz: for every frequency bin it predicts a complex filter spanning several neighbouring frames. This can reconstruct the periodic, harmonic structure of voiced speech that a gain mask alone cannot recover. DeepFilterNet2 made the network efficient enough for embedded devices. DeepFilterNet3 added perceptually motivated changes and is the current public model, with an algorithmic latency of about 40\,ms (20\,ms window, 10\,ms hop, two frames of look-ahead). DeepFilterNet is a common open baseline for real-time full-band enhancement.

\textbf{FastEnhancer}~\cite{ahn2026fastenhancer} targets the lowest possible processing time per frame on CPUs rather than the lowest number of operations. It encodes the STFT with strided convolutions and processes it with ``RNNFormer'' blocks: a GRU runs along time, which keeps the model streamable, and multi-head self-attention runs across frequency within each frame. Several sizes are released (T, B, S, M, L). We use FastEnhancer-B at 48\,kHz (1024-sample window, 512-sample hop). It has about 91k parameters, and its authors report a real-time factor of about 0.02 on a server CPU. Its reported quality on VoiceBank-DEMAND is competitive with much larger models such as BSRNN and with other ultra-light models such as GTCRN~\cite{rong2024gtcrn} and FSPEN~\cite{yang2024fspen}.

\textbf{Resemble Enhance}~\cite{resemble2023enhance} is an open-source speech enhancement tool trained on 44.1\,kHz speech. It has two modules: a \emph{denoiser}, a U-Net on the STFT magnitude and phase that separates speech from noise; and an \emph{enhancer}, a latent conditional flow-matching model followed by a vocoder, which restores distortions and extends the bandwidth. The enhancer is generative and processes whole utterances, so the tool works offline. We fine-tune and evaluate its denoiser module, which serves in this study as a high-capacity, non-real-time reference.

\textbf{Inworld Voice Isolator}~\cite{inworld2026isolator} is the prior work closest to ours. Version~1 was released under Apache-2.0. It is a 48\,kHz band-split dual-path network: the spectrum is cut into 46 bands, the blocks alternate between attention and Mamba, and the model predicts a bounded complex mask plus a residual. It comes as two checkpoints: an offline one (64M parameters, two-sided context of 8\,s) and a real-time one (58M parameters, causal, 20\,ms look-ahead and 63\,ms algorithmic latency). About 10,000\,h of training data were used. They deliberately include conversational and expressive speech, character voices, whispering, singing and the speaker's own non-verbal sounds (laughter, breaths, sighs). The stated goal is to keep these sounds and remove everything else. The VIBE benchmark that comes with it scores the preservation of laughs and breaths as well as noise suppression, but its evaluation set is not distributed. The training data are described only by category, and shouting is not one of the categories. No training code is released, so the model cannot be fine-tuned. It is also about 25 times larger than DeepFilterNet3. We therefore evaluate it as released, as a reference.

\textbf{Other systems.} Many other enhancement models exist: real-time research models such as PercepNet~\cite{valin2020percepnet}, DCCRN~\cite{hu2020dccrn}, Demucs~\cite{defossez2020demucs}, GTCRN and FSPEN; larger offline models such as band-split RNNs and the diffusion and flow-matching models described in the Introduction; and commercial real-time noise suppression for calls and streaming, such as Krisp and NVIDIA Broadcast, which is closed and cannot be retrained. We chose the four models above because they cover the latency and compute range of interest, and because their training code is public. Fine-tuning them on UDC data is possible, and the comparison can be reproduced.

\subsection{Large-scale public datasets}

Data-driven denoisers are trained on synthetic mixtures: clean speech is mixed with noise at random SNRs, and the model learns to recover the clean signal. The clean-speech corpora therefore define what the model treats as ``speech'' worth keeping, and the noise corpora define what it learns to remove.

\textbf{Clean speech.} The most used corpora are read speech recorded in controlled conditions: VCTK~\cite{veaux2017vctk} (110 speakers, about 44\,h); the VoiceBank-DEMAND benchmark~\cite{valentini2016investigating}, built from 30 VCTK speakers and still the most reported enhancement benchmark; LibriSpeech~\cite{panayotov2015librispeech} and LibriTTS~\cite{zen2019libritts}, audiobook readings from LibriVox, with LibriTTS-R~\cite{koizumi2023librittsr} a restored version of LibriTTS (585\,h, 2,456 speakers); and the DNS Challenge corpora~\cite{reddy2020dns}, whose clean read speech is also drawn mainly from LibriVox, filtered for quality. Larger and more varied corpora have since been collected from the web: Common Voice~\cite{ardila2020commonvoice}, crowd-sourced read sentences in many languages recorded on users' own devices; GigaSpeech~\cite{chen2021gigaspeech}, 10,000\,h of transcribed audiobooks, podcasts and YouTube; YODAS~\cite{li2023yodas}, several hundred thousand hours of multilingual YouTube speech; and Emilia~\cite{he2024emilia} with its Emilia-YODAS extension, over 100k hours of in-the-wild multilingual speech processed with an automatic pipeline (source separation, speaker diarisation, segmentation and DNSMOS filtering) for speech generation. At the other extreme, EARS~\cite{richter2024ears} was designed for enhancement. It contains 107 speakers recorded anechoically at 48\,kHz, about 100\,h, and deliberately includes emotional speech, whispering, shouting and non-verbal sounds such as laughing and crying, each as a separate prompt.

\textbf{Noise.} Noise sets include DEMAND~\cite{thiemann2013demand}, MUSAN~\cite{snyder2015musan}, and clips selected from AudioSet~\cite{gemmeke2017audioset} and Freesound / FSD50K~\cite{fonseca2022fsd50k}, as in the DNS Challenge noise set. Recent challenges such as URGENT~\cite{zhang2024urgent} combine several of these speech and noise corpora into one large, filtered training set to improve generalisation across distortions and sampling rates.

\textbf{Coverage of spontaneous vocal events.} Both kinds of corpus are built for intelligible, mostly narrative speech. Read-speech corpora contain almost no laughter, shouting, crying or singing. Quality filters on web corpora (DNSMOS, SNR, single-speaker checks) tend to remove exactly the expressive and noisy segments that contain them. Noise corpora often label human vocalisations (laughter, crowd, screaming) as noise, which teaches the model to suppress them. Our analysis confirms this. Every open corpus we sampled has a much higher SNR than gaming voice chat (Figure~\ref{fig:snr_c50}), and only 0.8--7.5\% of its clips contain a non-speech vocal event, against 29.5\% for UDC traffic (Figure~\ref{fig:vocal_events}). EARS is the exception, but its events come from isolated prompts by 107 speakers rather than from running conversation. No large public corpus covers spontaneous, expressive speech recorded under the device and noise conditions of online gaming. This is the gap our domain-specific anonymized user data fills.

%==========================
\section{Dataset analysis}
\label{sec:analysis}

\subsection{Datasets}

We chose the open corpora to cover the three kinds of data that speech enhancement and speech generation models are usually trained on: read speech recorded in controlled conditions, speech collected from the web, and expressive speech recorded on purpose. English subsets are used throughout, to match the majority language of UDC.

\textbf{Read speech, controlled recording.}
\textit{VCTK}: 110 English speakers with a range of accents, each reading about 400 newspaper sentences in a studio at 48\,kHz. VCTK underlies the VoiceBank-DEMAND benchmark. We use the 48\,kHz microphone-1 recordings, about 10 clips per speaker.
\textit{LibriTTS-R}: audiobook readings from LibriVox, segmented for text-to-speech and restored with a speech-restoration model to remove noise and reverberation. We sample the train-clean-100 subset, up to 41 clips per speaker.
\textit{DNS read speech (clean)}: the clean read-speech portion of the Deep Noise Suppression challenge data, also mostly LibriVox audiobooks filtered for quality. It is the clean-speech training source of many published denoisers, including the DNS baselines. We sample the 48\,kHz full-band clips, up to 10 per reader.

\textbf{Speech collected from the web or from volunteers.}
\textit{Common Voice 19 (English)}: volunteers read prompted sentences into their own microphones, so recording devices and rooms vary much more than in studio corpora. The speech is still read, not spontaneous. We sample validated clips, up to 10 per contributor.
\textit{GigaSpeech XS}: the smallest (10\,h) subset of GigaSpeech, a transcribed ASR corpus of audiobooks, podcasts and YouTube. It mixes read and conversational speech. It has no speaker labels, so it appears only in the per-clip analyses.
\textit{Emilia (English)} and \textit{Emilia-YODAS (English)}: in-the-wild speech from video and podcast platforms, processed for speech generation. The processing pipeline separates speech from music and background, splits it by speaker and segment, and keeps segments with a high DNSMOS score. Emilia-YODAS applies the same pipeline to YouTube audio from YODAS.
\textit{YODAS (English)}: multilingual YouTube speech. We use our internal quality-filtered subset of YODAS v3 (yodas-v3-subset-v2), the subset used for our own voice models, so it reflects our training data rather than raw YODAS.

\textbf{Expressive speech recorded on purpose.}
\textit{EARS}: 107 speakers recorded in an anechoic chamber at 48\,kHz, released as a benchmark for speech enhancement. Besides read text, each speaker performs prompted emotional speech in many styles, whispering, high- and low-pitched and loud speech, and non-verbal sounds such as laughing, crying, coughing and sighing. It is the only open corpus here that deliberately contains the vocal events we study. They appear as separate prompts, however, not within running conversation.

The web corpora are large, so we read a limited number of archive shards and sampled within them (Emilia, Emilia-YODAS and YODAS: two shards each). Their samples may therefore over-represent some sources, and their statistics should be read as indicative rather than as exact properties of the full corpora. The read-speech corpora and EARS were sampled across all speakers.

\begin{table}[t]
  \caption{Open-corpus samples used in the analysis. ``Full corpus'' is the size reported in the dataset's publication.}
  \label{tab:corpora}
  \centering
  \footnotesize
  \setlength{\tabcolsep}{3pt}
  \begin{tabular}{lrrrl}
    \toprule
    Corpus & Clips & Hours & Speakers & Full corpus \\
    \midrule
    VCTK & 1,100 & 1.1 & 110 & $\sim$44\,h, 110 spk \\
    EARS & 1,070 & 4.2 & 107 & $\sim$100\,h, 107 spk \\
    LibriTTS-R & 9,216 & 15.5 & 247 & 585\,h, 2,456 spk \\
    DNS read (clean) & 9,864 & 28.3 & 1,000 & -- \\
    Common Voice 19 EN & 10,000 & 14.6 & 1,730 & -- \\
    GigaSpeech XS & 9,389 & 10.0 & n/a & 10\,h \\
    Emilia EN & 9,237 & 23.9 & 2,023 & -- \\
    Emilia-YODAS EN & 10,000 & 24.9 & 1,701 & -- \\
    YODAS EN & 10,000 & 35.4 & 6,546 & -- \\
    \bottomrule
  \end{tabular}
\end{table}

\subsection{Analysis methodology}

We describe UDC and the open corpora with the same automatic measures, so that every figure compares like with like.

\textbf{Data.} For UDC we analysed every clip recorded in 30 consecutive days of traffic (17 October -- 15 November 2026): 4.8 million clips, 17,559 hours. For each open corpus we drew a seeded random sample of up to 10,000 clips, with at most 10 clips per speaker so that no speaker dominates (Table~\ref{tab:corpora}). For this analysis every clip is decoded to 16\,kHz mono, the rate the analysis models expect; the training sets of Section~\ref{sec:training} are exported separately from the original recordings at 48\,kHz, and only full-band clips are kept. UDC clips are analysed in full (5--15\,s), and open-corpus clips on their first 20\,s. Speakers are the corpus speaker ids; for UDC they are the anonymized account ids.

\textbf{Speech activity.} Silero VAD~\cite{silero2021vad} gives the seconds and fraction of speech in each clip. A clip counts as having no speech when less than 5\% of it is detected as speech and the AST speech score (below) is under 0.3. These clips are excluded from all speech measures. The vocal-event analysis additionally requires at least 1\,s of detected speech.

\textbf{Noise and reverberation.} Brouhaha~\cite{lavechin2023brouhaha} jointly predicts speech activity, SNR and C50 for every frame of about 17\,ms. C50 is the ratio of early (first 50\,ms) to late room-response energy: low values mean reverberant, and above about 20\,dB the recording is practically dry. Per clip we take the median SNR and C50 over the frames Brouhaha marks as speech, since non-speech frames carry no meaningful estimate (Figure~\ref{fig:snr_c50}).

\textbf{Sound events.} We tag each clip with the Audio Spectrogram Transformer fine-tuned on AudioSet (AST~\cite{gong2021ast}; checkpoint \emph{ast-finetuned-audioset-10-10-0.4593}). It runs on 2\,s windows with a 1\,s hop, and a label's clip score is its maximum over the windows. The 527 AudioSet labels are grouped by the AudioSet ontology into categories: non-speech vocal events (laughter, crying/whimpering, shout/scream, singing, sigh/groan, breath sounds, cough/sneeze, humming/whistling, whispering) and background noise groups (music, keyboard typing, impacts/handling, animals, and others). An event is counted as present when its best label scores at least 0.2. A longer clip has more chances to contain an event, so the event shares in Figure~\ref{fig:vocal_events} use only clips with 4--20\,s of analysed audio in every dataset. Listening to samples showed that most of UDC's ``animal'' detections are human imitations and non-verbal vocalisations (meows, barks, gasps), not real animals.

\textbf{Pitch.} Mean F0 is estimated with SwiftF0~\cite{nieradzik2025swiftf0}, a small CNN pitch tracker with 16\,ms frames. A frame is voiced when SwiftF0's confidence is at least 0.5. Per clip we average F0 over voiced frames and keep only clips with at least 1\,s voiced; a speaker's mean F0 is the mean over their clips (Figure~\ref{fig:f0}). For UDC we used a random sample of 4,000 clips per day from 5 days inside the window (21--25 October 2026), which is enough for a per-speaker distribution.

\subsection{How UDC differs from the open corpora}

Table~\ref{tab:corpora} summarises the open-corpus samples. Each has between 1,100 and 10,000 clips (1--35\,h) from 107 to 6,546 speakers. The UDC window has 4.8 million clips from 173,000 speakers. Three differences stand out: UDC is noisier, its speakers have higher-pitched voices, and its speech is far more spontaneous.

\begin{figure*}[!tp]
  \centering
  \includegraphics[width=\textwidth]{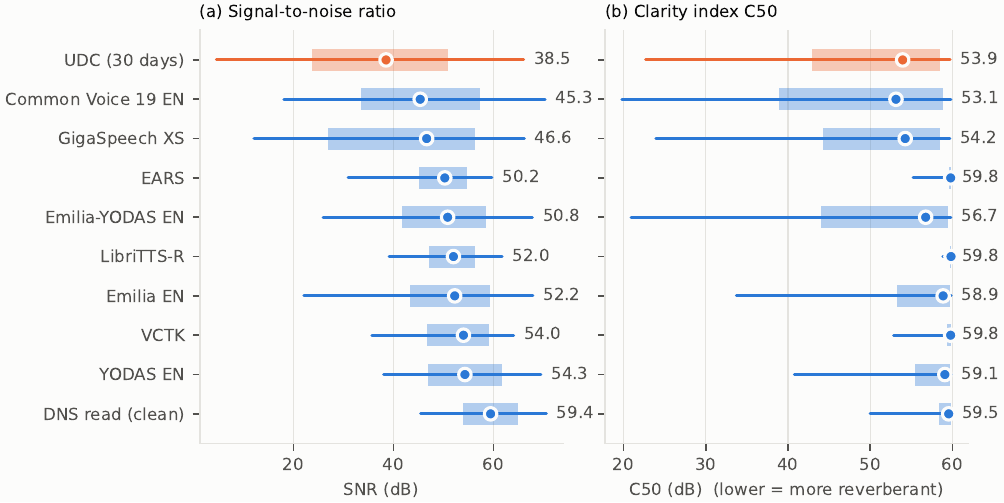}
  \caption{Per-clip SNR (a) and C50 (b), estimated with Brouhaha over the speech frames of clips containing speech. Boxes span p25--p75, whiskers p5--p95, dots mark the median (value on the right). UDC (30 days, 4.5M clips with speech) has a median SNR of 38.5\,dB, 7--21\,dB below every open corpus, with a much heavier low-SNR tail (p5 $\approx$ 5\,dB). C50 medians are comparable to the crowd-sourced corpora (Common Voice, GigaSpeech), so reverberation is not what distinguishes UDC.}
  \label{fig:snr_c50}
\end{figure*}

\textbf{UDC is noisier.} UDC is recorded on consumer microphones during play, and this shows in Figure~\ref{fig:snr_c50}. Its median speech SNR is 38.5\,dB, 7--21\,dB below every open corpus. Its low-SNR tail is much heavier: 5\% of UDC clips with speech are below 4.6\,dB, against 12\,dB or more for every open corpus. Reverberation does not set UDC apart. Its median C50 (54\,dB) is close to that of the crowd-sourced Common Voice and GigaSpeech, and most clips are practically dry. Users record close to the microphone, so the problem is additive noise, not room acoustics. This noise is what our denoisers must remove. It also means that UDC as recorded cannot be used for training targets. The clean training sets described in Section~\ref{sec:training} keep only clips that pass strict SNR, C50 and quality filters, about 1.5\% of the analysed clips.

\begin{figure*}[!tp]
  \centering
  \includegraphics[width=\textwidth]{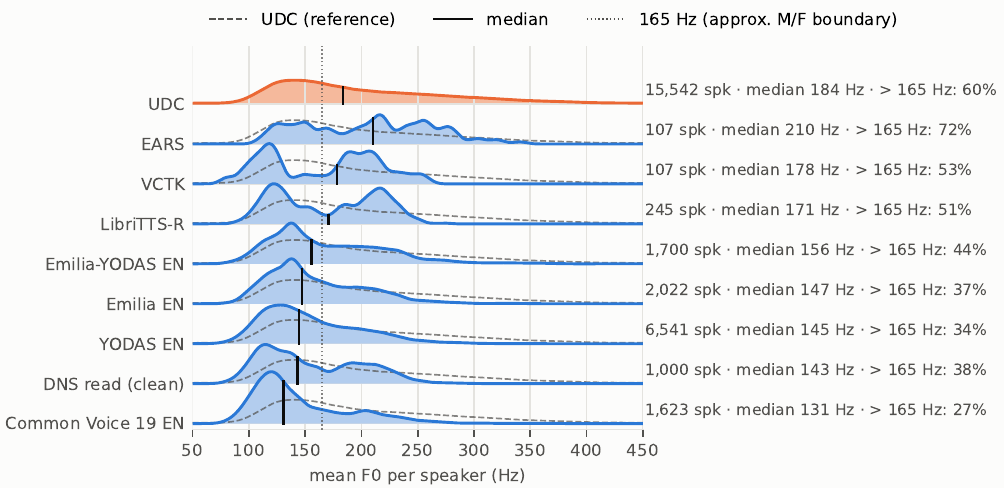}
  \caption{Distribution of mean F0 per speaker (SwiftF0, voiced frames, clips with $\geq$1\,s voiced), shown as smoothed densities (Gaussian kernel, 6\,Hz) with the median marked. Open corpora are ordered by median; the dashed outline in each row is the UDC distribution, for reference. The dotted line at 165\,Hz is a rough male/female boundary. UDC (15.5k speakers) has a median of 184\,Hz, with 60\% of speakers above 165\,Hz and a long tail: 14\% of speakers are above 300\,Hz, against at most 2.1\% in the open corpora (4.7\% in EARS, where the high values come from its high-pitch and non-verbal prompts). The web corpora (Common Voice, YODAS, Emilia) are dominated by low-pitched voices (medians 131--156\,Hz). The read-speech corpora (LibriTTS-R, VCTK, DNS) show two clear male/female peaks, which UDC lacks.}
  \label{fig:f0}
\end{figure*}

\textbf{UDC speakers have higher-pitched voices.} Figure~\ref{fig:f0} compares the mean F0 per speaker. UDC has a median of 184\,Hz, above every open corpus except EARS (210\,Hz). It has a long upper tail: 14\% of UDC speakers average above 300\,Hz, against at most 2.1\% in the web and read-speech corpora. The read-speech corpora show two clear peaks, for male and female voices; UDC has a single broad distribution instead. The difference is not explained by gender. An internal speaker-attribute model classifies 70\% of UDC clips as male and 30\% as female, close to English YODAS (75\% and 25\%). Within each group, UDC voices are higher: for male voices the median clip F0 is 158\,Hz for UDC against 133\,Hz for YODAS, with 14\% of UDC male clips above 250\,Hz; for female voices it is 246\,Hz against 194\,Hz. Higher pitch within each gender suggests a younger speaker population, which matches the gaming audience the application serves. Part of the shift may also come from the raised, excited voice of gameplay. Either way, UDC covers a part of the voice space that the open corpora barely reach. EARS reaches high pitch only through its high-pitch and non-verbal prompts.

\begin{figure*}[!tp]
  \centering
  \includegraphics[width=\textwidth]{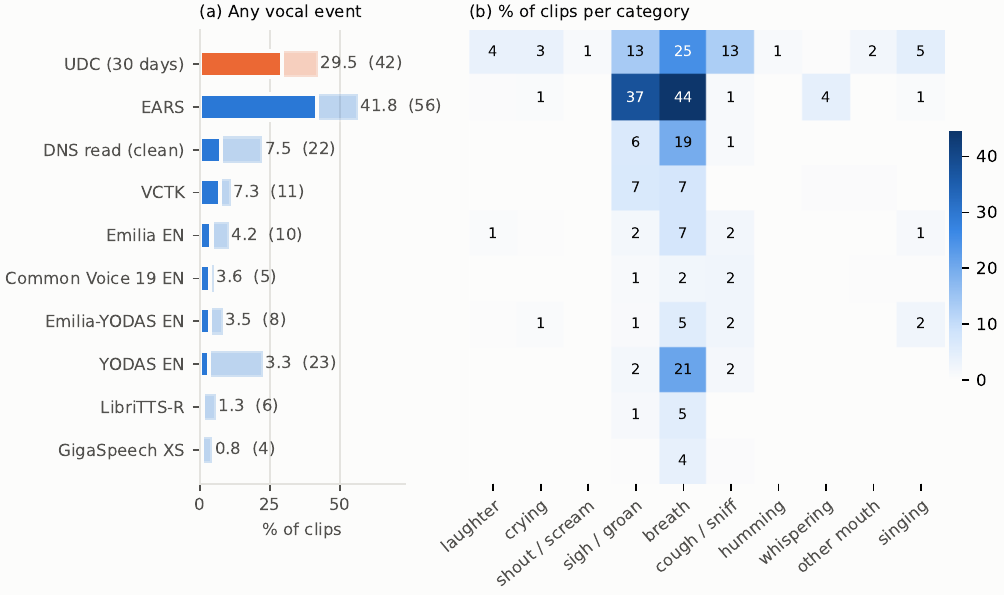}
  \caption{Share of clips with speech containing a non-speech vocal event (AST AudioSet tagger, label score $\geq$0.2). Only clips with 4--20\,s of analysed audio are counted, so all datasets are matched on duration. (a) Any event, excluding breath sounds (solid) and including them (light). (b) Breakdown by category. Excluding breath, 29.5\% of UDC clips contain an event, against 0.8--7.5\% for the open corpora. The only exception is EARS, which records non-verbal vocalisations on purpose. UDC is also the only dataset with substantial laughter (3.5\%), crying/whimpering (3.5\%), coughs/sniffs (12.8\%) and singing (4.7\%).}
  \label{fig:vocal_events}
\end{figure*}

\textbf{UDC speech is more spontaneous.} Figure~\ref{fig:vocal_events} counts the clips that contain a non-speech vocal event, with all datasets matched on clip duration. Excluding breath sounds, 29.5\% of UDC clips contain one. The open corpora other than EARS range from 0.8\% to 7.5\%. UDC is also the only dataset with substantial laughter (3.5\% of clips), crying (3.5\%) and singing (4.7\%) within running speech. EARS has these events too, but as separate prompted performances, not mixed into conversation. The corpora that denoisers are usually trained on therefore teach them almost nothing about these sounds. The UDC training subsets are built to fill this gap.

%==========================
\section{Training denoising models}
\label{sec:training}

\subsection{UDC training subsets}

All training subsets are drawn from the analysis of Section~\ref{sec:analysis}. Clips are selected from their scan values, and samples of every set were checked by listening. Every UDC set is split by user into train (90\%), validation (5\%) and test (5\%), using a stable hash of the anonymized account id. The split is therefore the same in every set, and no user's voice or room appears in both training and evaluation. Clips are exported from the original recordings as 48\,kHz mono FLAC.

\textbf{Clean speech (udc\_clean\_v1, udc\_clean\_30d).} A clip is kept as a clean target only if it passes all of these filters: it contains speech, with at least 3\,s of speech detected by Brouhaha; SNR median $\geq$60\,dB and 10th percentile $\geq$40\,dB; C50 median $\geq$45\,dB and 10th percentile $\geq$35\,dB (practically dry); full 48\,kHz bandwidth; no clipping (peak $<$0.99); SQUIM PESQ $\geq$3.0; and every AST background-noise group $<$0.1. The filters are strict. Of the 815,129 clips of 21--25 October 2026, 770,598 contain speech and 12,023 pass every filter. The SNR filter alone removes 91\% of speech clips, and band-limited audio and clipping remove about half of the rest. Clips with a non-speech vocal event (vocal group $\geq$0.5) or AST ``animal'' sounds $\geq$0.3 are kept whenever they pass these filters, but few do. The remaining speech clips are capped at 10 per user (20 for the 30-day set). udc\_clean\_v1 (21--25 October) has 11,233 clips (39.4\,h, 5,445 users), and udc\_clean\_30d (17 October -- 15 November) has 62,274 clips (218\,h, 15,874 users).

\textbf{Vocal events (udc\_vocal\_30d).} The clean filter removes almost all expressive clips. Shouted clips usually clip somewhere, and SQUIM PESQ and Brouhaha also penalise the shouted or sung voice itself, not only noise. A separate set therefore takes the 30-day clips with a vocal event under relaxed quality gates that still exclude background noise: full 48\,kHz bandwidth; at most 0.1\% of samples clipped; every AST background-noise group $<$0.1 (a cappella singing may score up to 0.5 on ``Music'' when no instrument label is present); SNR median $\geq$25\,dB and 10th percentile $\geq$10\,dB; C50 median $\geq$35\,dB and 10th percentile $\geq$20\,dB; and at least 1\,s of speech. Each clip goes to its strongest vocal group: shout/scream, laughter, crying, singing (score $\geq$0.3), or other non-verbal vocalisations ($\geq$0.5, capped at 8,000 clips). Each user contributes at most 5 clips per group, and clips already in udc\_clean\_30d are excluded. The set has 45,353 clips (166\,h, 26,005 users): 18,417 singing, 9,862 laughter, 8,024 crying, 8,000 other non-verbal vocalisations and 1,050 shout/scream.

\textbf{Noise (udc\_noise\_v1).} As part of the User Data Collection experiment we also recorded short ``silence'' fragments without speech, which capture each user's real background. We scanned 1,000 of them per day over 81 days (July--October 2026). A fragment is rejected if it shows speech leakage (more than 0.5\,s of VAD speech or AST speech $\geq$0.3), any human vocal sound, including the ``animal'' sounds ($\geq$0.3), or digital silence (below $-65$\,dBFS), clipping, or less than full bandwidth. 12,547 fragments remain (35\,h, 11,001 users). Each is labelled by its main AST group: 40\% room tone with no dominant event, 32\% keyboard typing, 8\% impacts and handling, 6\% music, and the rest tools, mouse clicks, stationary hum and others. The same noise set is used by every fine-tune.

\begin{figure*}[!tp]
  \centering
  \includegraphics[width=\textwidth]{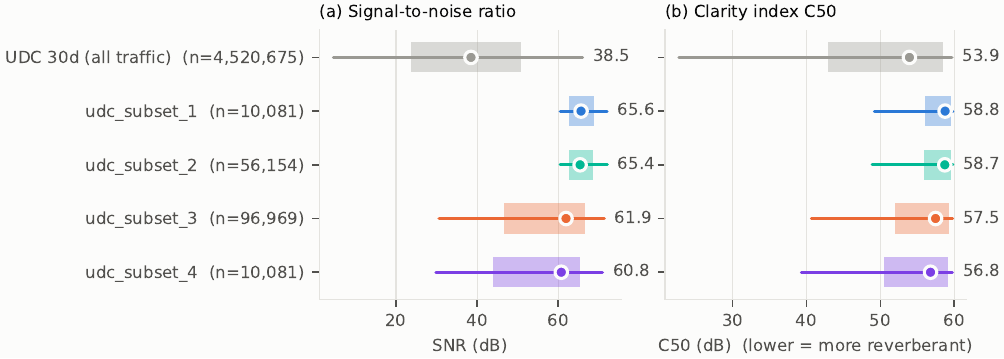}
  \caption{SNR (a) and C50 (b) of the UDC training subsets (train splits, each clip counted once) and of UDC 30-day traffic (Brouhaha, median over speech frames; box p25--p75, line p5--p95, dot = median). The clean filter places \sub{1} and \sub{2} far above typical traffic: median SNR 65\,dB against 38.5\,dB, with every clip above 60\,dB. The vocal-event clips of \sub{3} and \sub{4} pass looser gates, which widens their SNR range (p5 $\approx$ 30\,dB) and lowers C50 slightly. Their clean targets are therefore somewhat noisier, a possible confound when comparing them with \sub{1} and \sub{2}.}
  \label{fig:subset_snr_c50}
\end{figure*}

\begin{figure*}[!tp]
  \centering
  \includegraphics[width=\textwidth]{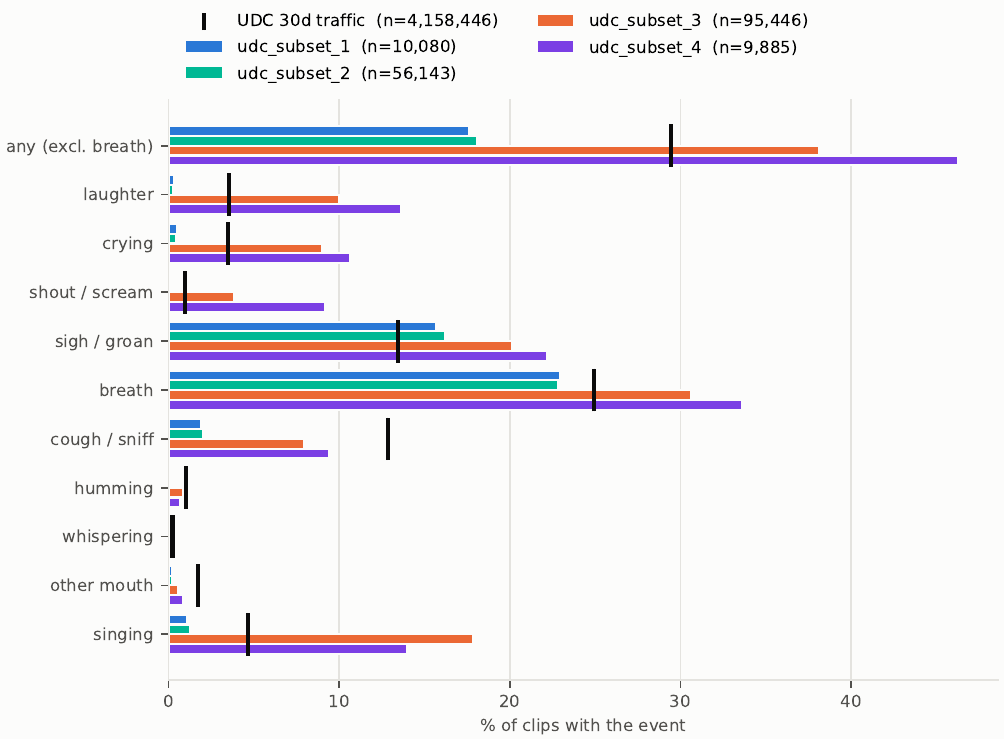}
  \caption{Share of clips with each non-speech vocal event in the UDC training subsets (AST label score $\geq$0.2, clips with speech, 4--20\,s; \sub{3} counts shout/scream clips $\times$4 as drawn in training). Black ticks mark UDC 30-day traffic. \sub{1} and \sub{2} are almost identical. The clean filter keeps breaths and sighs but removes nearly all laughter (0.3\%), crying (0.5\%), shouting (0.0\%) and singing (1.2\%), well below their rates in traffic. \sub{3} raises them to 10.0\% laughter, 9.0\% crying, 3.8\% shouting and 17.9\% singing, above traffic. \sub{4} has the highest share of clips with any event excluding breath (46.3\%), with 13.6\% laughter, 10.6\% crying, 9.2\% shouting and 14.0\% singing.}
  \label{fig:subset_events}
\end{figure*}

\textbf{Training subsets.} The fine-tunes differ only in their clean speech (Table~\ref{tab:subsets}). \sub{4} keeps 5,041 random clips of \sub{1} and replaces the rest with udc\_vocal\_30d clips: all 944 shout/scream training clips, 1,230 laughter, 1,228 singing, 819 crying and 819 other non-verbal clips. It tests whether vocal content helps at a fixed data size, without the extra data of \sub{3}. Figures~\ref{fig:subset_snr_c50} and~\ref{fig:subset_events} compare the recording conditions and vocal-event content of the subsets.

\begin{table}[t]
  \caption{UDC training subsets (train split). The fine-tunes differ only in their clean speech.}
  \label{tab:subsets}
  \centering
  \footnotesize
  \setlength{\tabcolsep}{2.5pt}
  \begin{tabular}{p{0.2\columnwidth}p{0.38\columnwidth}rrr}
    \toprule
    Subset & Clean speech & Clips & Hours & Users \\
    \midrule
    \sub{1} & udc\_clean\_v1 (5 days) & 10,081 & 35.4 & 4,909 \\
    \sub{2} & udc\_clean\_30d (30 days) & 56,154 & 196.6 & 14,311 \\
    \sub{3} & \sub{2} + udc\_vocal\_30d, shout/scream drawn $\times$4 & 96,969 & 345.7 & 30,993 \\
    \sub{4} & half of \sub{1} + half vocal events, same size as \sub{1} & 10,081 & 35.9 & 8,840 \\
    \bottomrule
  \end{tabular}
\end{table}

\subsection{Fine-tuning the denoisers}

Each of the four denoisers is fine-tuned from its public pretrained checkpoint with the training code released with it (Table~\ref{tab:recipes}). Within a model family every fine-tune uses the same recipe, number of updates and noise; only the clean speech changes between \sub{1} to~4. The larger subsets are therefore seen fewer times per clip, not trained for longer. Training pairs are made on the fly, as each recipe does: a random excerpt of a clean clip is mixed with a random noise excerpt at a random SNR, sometimes after convolving the speech with a room impulse response. The noise comes from each model's original noise corpora with udc\_noise\_v1 added, so about 30\% of noise draws are real UDC backgrounds (60\% for RNNoise). As a further reference, each family is also trained from random initialisation on the \sub{2} data with its original from-scratch recipe. All evaluation uses only clips from test-split users, so no evaluated voice or room was seen in training.

\begin{table*}[!tp]
  \caption{Fine-tuning recipes. Every fine-tune of a family uses the same recipe; only the clean speech differs.}
  \label{tab:recipes}
  \centering
  \footnotesize
  \setlength{\tabcolsep}{3pt}
  \begin{tabular}{p{0.11\textwidth}p{0.12\textwidth}p{0.05\textwidth}p{0.37\textwidth}p{0.16\textwidth}p{0.1\textwidth}}
    \toprule
    Model & Start & Rate & Mixtures & Fine-tuning schedule & From scratch \\
    \midrule
    RNNoise & official rnnoise10Ga\_12 & 48\,kHz & RNNoise feature dump: 50k sequences of 20\,s ($\sim$278\,h), random speech/noise gains and RIRs; noise 60\% UDC, 40\% DNS + FSD50K + MUSAN with keyboard/MUSAN foreground events & 20 epochs, batch 128, LR 1e-4 & 200 epochs, LR 1e-3 \\
    DeepFilterNet3 & official DeepFilterNet3 & 48\,kHz & 3\,s excerpts, SNR $\in\{-5,0,5,10,20,40\}$\,dB plus noise-only samples, reverb $p=0.1$ (DNS RIRs); noise weights UDC 3, FSD50K keyboard 3, MUSAN 2, DNS 1, FSD50K 1 & 20 epochs $\times$ 630 steps of 64, LR 1e-4, 1 warm-up epoch & DNS recipe, 120 epochs, LR 1e-3 \\
    FastEnhancer-B & released B model & 48\,kHz & segmental SNR $-5$ to 20\,dB, no reverb; noise MUSAN + FSD50K + extra noise, UDC noise linked twice & 100 epochs $\times$ 256 steps of 64, LR 2e-4 & 500 epochs, LR 2e-3 \\
    Resemble Enhance (denoiser) & published enhancer\_stage2 & 44.1\,kHz & 3\,s excerpts, Resemble's own mixing and distortions ($p=0.5$), RIRs from MIT IR Survey + BUT ReverbDB; same noise as FastEnhancer-B & 50k steps, batch 16, peak LR 3e-5 (500 warm-up steps) & 200k steps, LR 1e-4 \\
    \bottomrule
  \end{tabular}
\end{table*}

%==========================
\section{Evaluation methodology}
\label{sec:evaluation}

We evaluate every model on three sets: two built from UDC recordings, and a public set described in Section~\ref{sec:youtube}. The UDC sets use only users of the test split, so no evaluated voice or room was seen in training by any fine-tune. Every model processes the same 48\,kHz inputs, and every output is time-aligned with its input before scoring.

\subsection{UDC evaluation sets}

\textbf{Synthetic UDC mixtures (with clean reference).} Each mixture combines a random udc\_clean\_v1 clip from a test-split user with a random udc\_noise\_v1 fragment from a test-split user. The SNR is drawn from $\{-5, 0, 5, 10, 15, 20\}$\,dB. The noise type is drawn uniformly from the seven most frequent UDC background groups: room tone, keyboard typing, impacts/handling, music, tools/mechanisms, mouse clicks and stationary hum. There are 200 mixtures. Their clean targets are mostly ordinary speech (185), with 9 clips containing non-verbal vocalisations and 6 with ``animal''-like human sounds. The mixtures are generated with a fixed seed, so every model sees identical inputs.

\textbf{Real UDC recordings (no clean reference).} To evaluate on real conditions rather than simulated ones, we drew 637 recordings of 585 test-split users from the 30-day scan, up to 25 per category with at most one clip per user and category. They are 10--15\,s long, the original Opus decoded to 48\,kHz. The categories cover the conditions found in Section~\ref{sec:analysis}: SNR bands ($<$5, 5--15 and 15--25\,dB); clean recordings (SNR $\geq$45\,dB and C50 $\geq$45\,dB); reverberant (C50 $<$20\,dB), band-limited ($\leq$16\,kHz sample rate) and clipped recordings; one category per main AudioSet background group, such as music, typing, impacts and fan/AC; and five vocal-event categories with an AST group score $\geq$0.5: laughter, shout/scream, crying, singing and other non-verbal vocalisations. Each clip has at least 2\,s of speech, and at least 0.5\,s for the vocal-event categories. A clip can belong to several categories.

\subsection{Public spontaneous-speech evaluation set from YouTube}
\label{sec:youtube}

Existing speech enhancement benchmarks contain minimal laughter, shouting, or singing (Figure~\ref{fig:vocal_events}). Furthermore, the UDC recordings comprise user data subject to limited opt-in consent and cannot be publicly released. To enable publication and reproducibility, we constructed a separate evaluation set of spontaneous gaming speech and singing, consisting exclusively of samples licensed for redistribution.

\textbf{Sourcing.} We searched YouTube with its Creative Commons filter using two kinds of query. Gaming queries combined 50 popular games with modifiers such as ``rage'', ``funny moments'' and ``with friends'', alongside generic gaming terms. A cappella and unaccompanied singing queries supplied clean singing. We kept only videos whose license field is exactly YouTube's \emph{Creative Commons Attribution} (CC BY 3.0), whose spoken language is English, that are at least 3 minutes long, and whose title and description do not suggest compilations, highlight reels, re-uploads, reactions to other creators' content or, for singing, covers of existing songs. We took at most one video per channel to avoid over-representing a single speaker. From each video we downloaded one 10-minute section, starting 1 minute in, at 48\,kHz.

\textbf{Clip extraction and automatic screening.} Each section was cut into 8--12\,s clips at voice-activity boundaries. Every clip was scored with the same tools as the UDC analysis: the AST AudioSet tagger (vocal event groups, the UDC noise groups, and musical instruments); Whisper-small language identification (English probability $\geq$0.8); voice activity (at least 50\% speech); an SNR estimate; ECAPA speaker embeddings of the two halves of the clip (cosine $\geq$0.3), to exclude speaker changes; and high-frequency band energy, to exclude band-limited audio.

\textbf{Clean set and synthetic mixtures.} Clean clips need a vocal event score $\geq$0.15, SNR $\geq$25\,dB, no UDC-type background noise (every noise group $<$0.15) and no music. AST also tags unaccompanied singing as ``Music'', so singing clips are instead required to have no musical-instrument label ($\leq$0.15). The target is 50 clean clips: 20 laughter, 15 shout/scream and 15 singing. Each clean clip is mixed with one noise clip from each of the four background categories most frequent in UDC: music, keyboard typing, crowd babble, and impacts/handling. Mixtures are made at 0, 5, 10 or 15\,dB SNR, cycled over clips and categories, giving 200 mixtures with clean references. The noise comes only from openly licensed sources: FSD50K clips under CC0 or CC BY 3.0 (non-commercial and Sampling+ licences are excluded, and Freesound attribution is kept), and, for music, 10 instrumental tracks from the Free Music Archive under CC BY 3.0, CC0 or the Public Domain Mark, screened with AST for absence of vocals. UDC noise recordings are never used in this set.

\textbf{Real noisy set.} A second subset contains laughter or shouting recorded over real background noise. Clips need a noise-group score $\geq$0.3 and an estimated SNR of 0--25\,dB. The target is 52 clips, 13 from each of the four noise categories. There is no clean reference for these clips, so they are evaluated non-intrusively.

\begin{table}[t]
  \caption{Public YouTube evaluation set.}
  \label{tab:youtube}
  \centering
  \footnotesize
  \setlength{\tabcolsep}{2.5pt}
  \begin{tabular}{p{0.15\columnwidth}p{0.36\columnwidth}p{0.2\columnwidth}p{0.21\columnwidth}}
    \toprule
    Subset & Content & Size (target) & Metrics \\
    \midrule
    Clean & Laughter, shout/scream, a cappella singing (CC BY YouTube) & 50 clips (20/15/15) & Reference for the mixtures; DNSMOS \\
    Clean + noise & Each clean clip $\times$ \{music, typing, crowd babble, impacts/handling\}, 0--15\,dB & 200 mixtures & PESQ-wb, STOI, SI-SDR, DNSMOS \\
    Real noisy & Laughter / shouting over real background noise & 52 clips (13 per category) & DNSMOS \\
    \bottomrule
  \end{tabular}
\end{table}

% results figures are defined here so they float onto the pages of the Results section
\begin{figure*}[!tp]
  \centering
  \includegraphics[width=\textwidth]{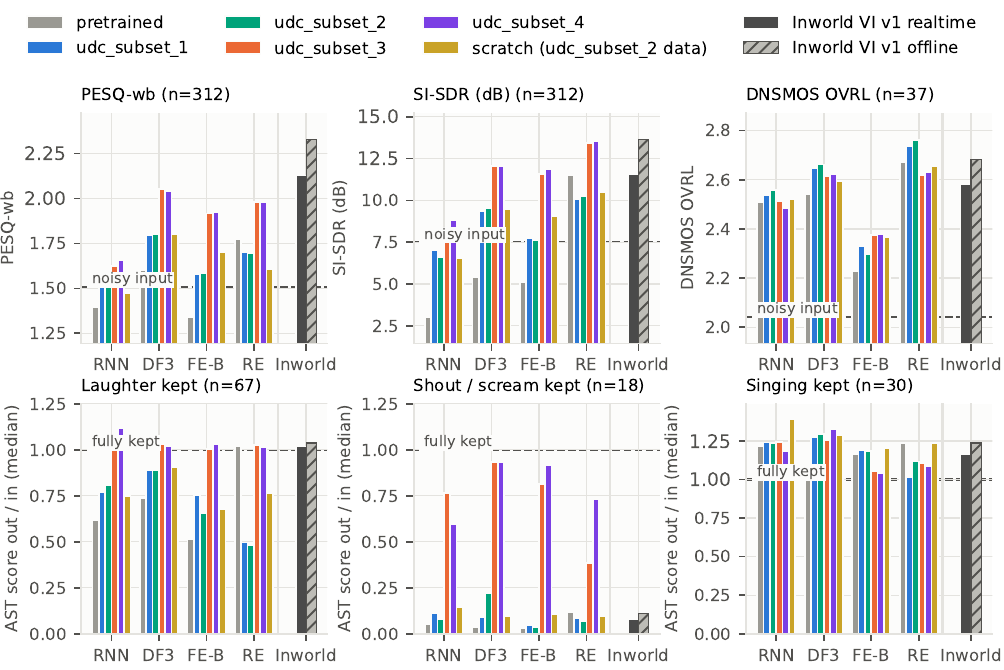}
  \caption{Public YouTube evaluation set of CC BY gaming and singing clips. Top: PESQ-wb and SI-SDR on 312 mixtures (clean laughter, shouting and singing clips mixed with four open-licence noise types at 0--15\,dB), and DNSMOS OVRL on 37 real noisy clips. Bottom: vocal event kept on the clean and real noisy clips (AST score after / before denoising). RNN: RNNoise, DF3: DeepFilterNet3, FE-B: FastEnhancer-B, RE: Resemble Enhance (denoiser). Grey bars on the right: Inworld Voice Isolator v1 (real-time and offline), not fine-tuned, shown for reference.}
  \label{fig:youtube}
\end{figure*}

\begin{figure*}[!tp]
  \centering
  \includegraphics[width=\textwidth]{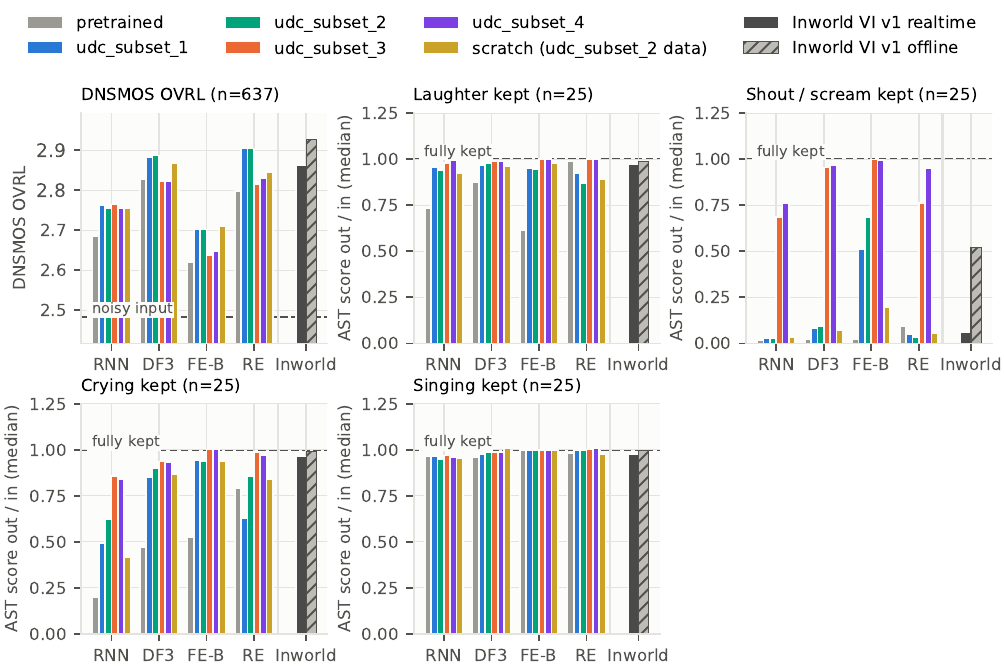}
  \caption{Real UDC recordings from test-split users (no clean reference). DNSMOS OVRL over all 637 clips; ``kept'' is the AST score of the clip's vocal event after denoising divided by the score before (1 = kept, 0 = removed), median over 25 clips per category. Model abbreviations as in Figure~\ref{fig:youtube}. Grey bars on the right: Inworld Voice Isolator v1 (real-time and offline), not fine-tuned, shown for reference.}
  \label{fig:real_udc}
\end{figure*}

\begin{figure*}[!tp]
  \centering
  \includegraphics[width=\textwidth]{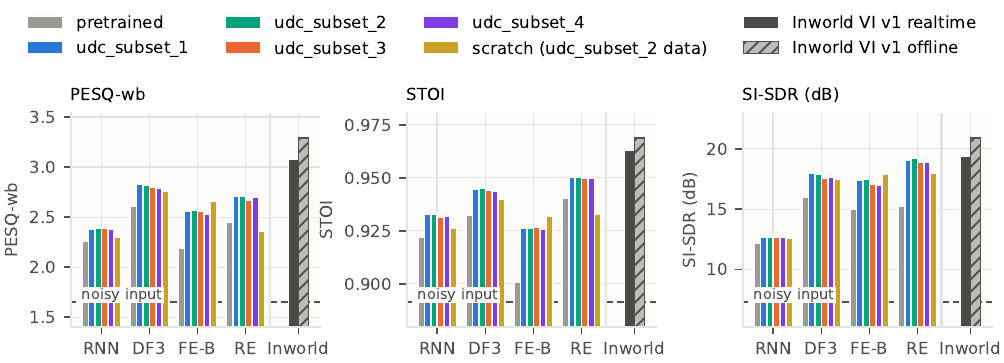}
  \caption{Synthetic UDC mixtures: 200 clean UDC clips from test-split users mixed with UDC noise at $-5$ to 20\,dB; PESQ-wb, STOI and SI-SDR against the clean clip (dashed line: unprocessed mixture). Grey bars on the right: Inworld Voice Isolator v1 (real-time and offline), not fine-tuned, shown for reference.}
  \label{fig:synthetic_udc}
\end{figure*}

\subsection{Objective metrics}

No single number captures what matters here: a denoiser should remove the background, leave the voice undistorted, and keep laughs, shouts and singing. We therefore report three kinds of measure. All are computed on outputs time-aligned with their inputs. Results are reported overall and per noise category, so models can be compared on the kinds of noise that dominate UDC.

\textbf{Intrusive metrics (clean reference available).} These compare the output with the clean signal before mixing, so they can only be used on the synthetic UDC mixtures and the YouTube mixtures.
\textit{PESQ}~\cite{itu2007p8622} (ITU-T P.862.2, wide-band mode) models human hearing: both signals are level-aligned, time-aligned and mapped to a loudness representation, and their audible differences are turned into a predicted listening-quality score of about 1 (bad) to 4.6 (excellent). It was designed for telephony codecs and runs on 16\,kHz audio, so it reflects quality in the speech band only and ignores content above 8\,kHz. It penalises residual noise and speech distortion together.
\textit{STOI}~\cite{taal2011stoi} correlates the temporal envelopes of the clean and processed signals in one-third-octave bands over short (about 384\,ms) windows, giving a score between 0 and 1 that tracks how intelligible the speech remains. It is insensitive to most quality differences at moderate and high SNR, where scores saturate above 0.9, so small differences between models are expected.
\textit{SI-SDR}~\cite{leroux2019sdr} (dB): the clean reference is optimally rescaled to the output, and SI-SDR is the energy ratio between that scaled reference and everything else in the output. Every deviation counts as distortion: residual noise, removed or smeared speech, and phase errors. It ignores overall gain changes. Because it compares waveforms sample by sample, it also penalises outputs that sound right but differ in phase, which mostly affects generative models.

\textbf{Non-intrusive metric (no reference needed).} \textit{DNSMOS P.835}~\cite{reddy2022dnsmos} is the only quality metric available for real recordings. A neural network trained on human ratings collected with the ITU-T P.835 protocol in the Deep Noise Suppression challenges, it predicts three mean opinion scores on a 1--5 scale: SIG (how natural and undistorted the speech sounds), BAK (how unobtrusive the background is) and OVRL (overall quality). It works on 16\,kHz audio. It was trained on ordinary conversational speech, so it may rate laughter, shouting or singing as distorted speech, and a model that removes them can gain BAK. This is why we add the preservation measure below.

\textbf{Vocal-event preservation.} For every clip whose input contains a laugh, shout, cry or singing, we run the AST AudioSet tagger used to build the datasets on both the input and the output. We report the ratio of the event group's score after denoising to its score before: 1 means the event is as recognisable as before; values near 0 mean the denoiser removed it; values slightly above 1 can occur when removing the noise makes the event clearer. We report the median over the clips of each category, which is robust to the few clips where AST scores fluctuate. The measure is computed on the real UDC vocal-event categories and on the YouTube clean and real noisy clips.

\textbf{Additional diagnostics (real UDC recordings).} \textit{Speech kept} is the ratio of VAD-detected speech duration after and before denoising; it flags models that suppress ordinary speech along with the noise. \textit{Residual noise} is, in each noise category, the AST score of that noise group in the output; lower is better.

%==========================
\section{Results}
\label{sec:results}

In this section, we show the improvements observed by fine-tuning the analyzed denoisers with domain-specific datasets. Each denoiser family is shown with its pretrained model, the \sub{1}, \sub{2}, \sub{3} and \sub{4} fine-tunes, and a model trained from scratch on the \sub{2} data. \sub{3} adds the UDC vocal-event set to \sub{2}. \sub{4} has \sub{1}'s size, with half of \sub{1}'s clean clips replaced by vocal-event clips. Every fine-tune uses the same pretrained start, training budget and noise as \sub{1}.

\subsection{Fine-tuning on UDC data}

Figure~\ref{fig:youtube} shows the YouTube evaluation set. It contains spontaneous gaming speech with no UDC users, recording chains or noise, so it tests whether the gains generalise beyond our own data. Figures~\ref{fig:real_udc} and~\ref{fig:synthetic_udc} show the UDC test sets. Fine-tuning on UDC data improves every model family on both. On the synthetic UDC mixtures, clean UDC speech raises PESQ by 0.12--0.37 and SI-SDR by 0.4--3.8\,dB over the pretrained models. On real UDC recordings, it raises DNSMOS OVRL by 0.05--0.11. On YouTube, the best fine-tune raises PESQ by 0.21--0.58 and SI-SDR by 2.0--6.8\,dB. Five days of clean speech (\sub{1}) are as good as 30 days (\sub{2}). Once the data matches the domain, more of the same data does not help.

\subsection{Vocal-event subsets}

Including domain-specific data filtered for vocal events improves their preservation. The pretrained and speech-only models remove most shouts, keeping at most 0.22 on YouTube. When fine-tuned on the subsets that include vocal events (\sub{3}/4), the models do better. They keep 0.73--0.93 of shouts on YouTube and 0.69--1.0 on real UDC. They keep laughter ($\approx$1.0) and crying (0.84--1.0). They are the best models on YouTube in every family, with PESQ 0.10--0.34 higher than the speech-only fine-tunes. Singing is kept by every model. The cost on ordinary speech is small: within 0.03 PESQ on the synthetic UDC mixtures, and 0.05--0.09 lower DNSMOS on real UDC recordings for three of the four families. \sub{4} (36\,h) does as well as \sub{3} (346\,h), so the composition of the data matters more than its size.

\subsection{Training from scratch}

Models trained from scratch on the \sub{2} data improve on the pretrained models but do not match the fine-tuned ones. On YouTube, the three real-time scratch models gain 0.08--0.36 PESQ and 3.5--4.1\,dB SI-SDR over their pretrained counterparts. On real UDC, all four improve DNSMOS. They stay below the vocal-event fine-tunes in every family (e.g.\ DeepFilterNet3 on YouTube: 1.80 against 2.05 PESQ). Like the speech-only models, they remove most shouts.

\subsection{Comparison with Inworld Voice Isolator}

Inworld Voice Isolator (grey bars) is a much larger model trained on about 10,000\,h that include expressive speech, evaluated as released. On YouTube, our fine-tuned models match it on speech quality: 2.05 PESQ and 13.5\,dB SI-SDR for our best model, against 2.13 and 11.6\,dB for Inworld's real-time model. They keep laughter, crying and singing as well as Inworld does but surpass it on shouting: Inworld keeps 0.08--0.11 of shouts on YouTube, against 0.73--0.93 for \sub{3}/4.

%==========================
\section{Conclusion and future work}
\label{sec:conclusion}

This paper studied speech denoising for spontaneous speech in online gaming voice chat, where players laugh, shout, cry and sing over game audio. We showed that anonymized, opt-in user data from a real application can adapt state-of-the-art denoisers to these conditions.

We compared 30 days of UDC traffic with nine open corpora, using the same automatic measures for all of them. UDC is recorded at a lower SNR, by speakers with a higher and more varied pitch. It also contains far more non-speech vocal events: 29.5\% of clips, against 0.8--7.5\% in the open corpora. From the same automatic annotations, we built clean-speech, vocal-event and noise training sets. All of them are split by user, so no evaluated voice or room is seen in training. With them we fine-tuned three real-time denoisers (RNNoise, DeepFilterNet3, FastEnhancer-B) and one offline denoiser (Resemble Enhance). We evaluated them on synthetic and real UDC recordings and on a public, CC BY licensed set of gaming speech from YouTube. The main findings are:
\begin{itemize}[leftmargin=*]
  \item \textbf{UDC vocal-event data improves denoising of spontaneous speech.} On the public YouTube set, which has no UDC users, recording chains or noise, fine-tuning on the UDC subsets with vocal events gives the best model in every family. PESQ rises by 0.21--0.58 and SI-SDR by 2.0--6.8\,dB over the pretrained models, and PESQ by 0.10--0.34 over fine-tuning on clean UDC speech only.
  \item \textbf{Including domain-specific filtered data improves preservation of vocal events.} The pretrained models remove most shouts, on YouTube and on real user recordings, and fine-tuning on clean UDC speech alone does not bring them back. Adding UDC clips filtered for vocal events does: shouts kept rise to 0.73--0.93 on YouTube and 0.69--1.0 on real UDC, against at most 0.22 for every other model, and laughter and crying are kept.
  \item \textbf{Composition matters more than size.} A 36\,h subset in which half of the clips contain vocal events does as well as a 346\,h one.
  \item \textbf{Training from scratch on UDC also helps.} Models trained from scratch on UDC data alone improve on their pretrained counterparts on spontaneous speech in the three real-time families (YouTube PESQ +0.08 to +0.36). They do not reach the fine-tuned models, so fine-tuning a public model remains the better recipe.
\end{itemize}
These results point to the training data, rather than the architecture or size of the model, as the main limitation of current denoisers on spontaneous speech. Domain-specific data, collected with user consent and kept anonymized, is a practical way to close this gap, even for small real-time models.

\textbf{Future work.} Several directions follow from this study. \emph{Suppression without losing vocal events}: the vocal-event fine-tunes suppress the background slightly less than the speech-only ones. Cleaner vocal-event targets, which currently pass looser quality gates (Figure~\ref{fig:subset_snr_c50}), or event-aware loss weighting could recover this without losing the vocal content. \emph{Languages}: the open corpora and the public evaluation set are English, while UDC contributors speak many languages. A per-language evaluation would show whether the gains hold across them.

%==========================
% \ifcameraready
% \section{Acknowledgements}
% \fi

\section{Generative AI use disclosure}
\label{sec:ai}

This manuscript was drafted by the authors and edited and polished with the assistance of a generative AI tool (Claude). All experimental design, implementation, and analysis were conducted by the authors, who assume full responsibility for the content.

\bibliographystyle{IEEEtran}
\bibliography{refs}

\end{document}